\documentclass[preprint,12pt]{elsarticle}

\usepackage{amsmath,amssymb}
\usepackage{graphicx}
\usepackage{booktabs}
\usepackage{multirow}
\usepackage{array}
\usepackage{xcolor}
\usepackage[hidelinks]{hyperref}

\graphicspath{{figures/}}

\newcommand{\vect}[1]{\mathbf{#1}}

\begin{document}

\begin{frontmatter}

\title{A Liquid Neural Network That Learns Expectation and Surprise for Fetal Heart Rate Deceleration Detection and Intrapartum Acidemia Prediction}

\author[ajums]{Negar Bakhtiari Nia\corref{cor1}}

\author[polimi]{Mostafa Khosh Chehreh\corref{cor1}}
\ead{mostafa.khosh@polimi.it}
\author[deib]{Ehsan Pouryousefzadeh}
\cortext[cor1]{Corresponding authors.}

\affiliation[ajums]{organization={School of Medicine, Ahvaz Jundishapur University of Medical Sciences},
            city={Ahvaz},
            country={Iran}}
\affiliation[polimi]{organization={Department of Civil and Environmental Engineering (DICA), Politecnico di Milano},
            city={Milan},
            country={Italy}}
\affiliation[deib]{organization={Department of Electronics, Information and Bioengineering (DEIB), Politecnico di Milano},
            city={Milan},
            country={Italy}}

\begin{abstract}
Cardiotocography (CTG) is read by eye against guideline rules and raises many false alarms. Most learning models classify the trace and return a score. We present CLiC-Net, a closed-form continuous-time (liquid) neural network that forecasts the fetal heart rate (FHR) of each 20-s step from the heart rate observed up to the previous step and the contraction around the step. The forecast error, or surprise, marks what the model did not expect. The state is held across signal gaps while the elapsed time accumulates, a clinical hypernetwork can set patient-specific time constants, and quantities from the NICE NG229 guideline join the classifier. On CTU-UHB (552 recordings, 56 with umbilical artery pH $<$ 7.10, repeated $5\times5$ cross-validation), CLiC-Net reached an AUC of 0.789 (95\% CI 0.724--0.849) and a PR-AUC of 0.333 (0.251--0.456), against 0.766 and 0.257 for a cross-attention network (differences not significant) and 0.594 and 0.123 for a reconstructed NG229 category. At the sensitivity of the NG229 ``pathological'' category it flagged 106 instead of 246 babies; its risks were calibrated internally (Brier 0.080, slope 0.91). Without deceleration labels, the surprise detected guideline-defined decelerations with an AUC of 0.762, against 0.587 for a naive forecast. Removing, exchanging or time-shifting the contraction signal raised the forecast error but did not reduce deceleration detection or acidemia prediction: the forecast draws mainly on the heart rate itself. Forecasting the FHR gives an acidemia predictor that raises fewer alarms and can be read in physiological terms. External validation is needed before clinical use.
\end{abstract}

\begin{keyword}
Cardiotocography \sep Fetal heart rate \sep Uterine contractions \sep Liquid neural networks \sep Fetal acidemia \sep Interpretable deep learning
\end{keyword}

\end{frontmatter}

\section{Introduction}
\label{sec:intro}

Continuous cardiotocography (CTG) records the fetal heart rate (FHR) and uterine contractions (UC) during labour so that hypoxia can be recognised before it causes acidemia and injury. Compared with intermittent auscultation, it halves neonatal seizures but increases caesarean and instrumental births, with no clear effect on cerebral palsy or perinatal death \cite{alfirevic2017cochrane}. The trace is read by eye against guideline definitions such as FIGO \cite{ayresdecampos2015figo} or the NICE guideline NG229 \cite{nice2022ng229}, and experts reading the same trace often disagree \cite{ayresdecampos1999inconsistencies,blackwell2011interobserver,hruban2015agreement}. The cost of this uncertainty falls mostly on healthy babies. In a population-based study, abnormal CTG patterns had a false-positive rate of 99.8\% for cerebral palsy \cite{nelson1996uncertain}. In a recent case--control study of 1092 births, NICE recognised 87.4\% of acidemic neonates at a specificity of 70.6\%, whereas FIGO reached 92.6\% specificity at only 50.8\% sensitivity \cite{fogelberg2026remodeled}. NICE catches acidemia; it does so at the price of many false alarms.

Computerised interpretation has not yet closed this gap. Two large trials of computer-supported CTG review, INFANT with about 46\,000 women \cite{brocklehurst2017infant} and a trial of central monitoring with Omniview-SisPorto \cite{nunes2017central}, did not improve neonatal outcome. Learning methods are mostly developed on the open CTU-UHB database \cite{chudacek2014ctu}, where results are hard to compare. Studies define acidemia at pH thresholds from 7.05 to 7.20 \cite{georgoulas2017investigating,francis2024machine} and evaluate on anything from repeated record-level cross-validation to single small splits. A logistic regression on four CTG features reaches an AUC of 0.74 \cite{benmbarek2023deepctg}; a deep model trained on 10\,182 US tracings reaches 0.72 on CTU-UHB without adaptation and 0.76 after fine-tuning, for pH $<$ 7.05 \cite{mccoy2025intrapartum}. Higher values come with caveats: 0.888 under three-fold cross-validation \cite{tjondronegoro2026ctgframe}, 0.83 on a test split with 11 positive records \cite{fridman2026foundation}, and AUCs near 0.98 from image-based models evaluated on segments \cite{zhao2019deepfhr}, a range that segment-level splits can produce when one recording falls on both sides of the split \cite{kapoor2023leakage}. PR-AUC, calibration and decision curves, which matter when one baby in ten is acidemic, are rarely reported.

Signal loss adds a second difficulty. FHR recordings drop out when the transducer slips or the mother moves, and most pipelines fill the gaps by interpolation \cite{campos2024fetal} or exclude recordings with too much missing signal, above 30\% in one cohort \cite{mccoy2025intrapartum} and above 20\% in another \cite{lin2026artificial}. Yet missingness carries information: in 36\,792 labours and in CTU-UHB, FHR dropout above 30\% was independently associated with asphyxia, with an odds ratio of 2.30 in CTU-UHB \cite{karmakar2025impact}. Smoothing over the gaps, or discarding the recordings that contain them, removes some of the cases that matter most.

Clinical guidelines enter learning models only at the edges. They are the label, when networks learn to reproduce a FIGO classification \cite{ogasawara2021deep}; as hand-crafted, guideline-inspired features for classical classifiers \cite{fergus2017classification,spilka2017sparse}; as pretraining targets, as in DeepCTG 2.0, whose convolutional layers first learn to predict baseline, accelerations, decelerations and variability \cite{benmbarek2025deepctg}; and as expert features fused with a deep network \cite{zhao2024hybrid}. In each design the guideline labels, summarises or initialises, but the model never sees the contraction-timed structure on which the guideline is built. To our knowledge, no study has given a learned model the complete output of the current guideline, with its feature colours, category, action level and contraction-timed deceleration types, or used those deceleration types to check what a model has learned without supervision. Whether a learned model needs them is a question we test.

The timing the guideline relies on is physiological. A contraction can compress the umbilical cord or the fetal head or reduce uteroplacental perfusion; the fall in heart rate that follows is mediated mainly by the peripheral chemoreflex \cite{lear2016myths}, and its shape, delay and recovery are what a clinician reads as a deceleration \cite{ugwumadu2014guidelines}. Warrick et al.\ modelled this response directly. They estimated the impulse response from uterine pressure to FHR \cite{warrick2009identification} and used its parameters, with baseline and variability, to detect half of the pathological cases at a 7.5\% false-positive rate \cite{warrick2010classification}. Hammerstein models later fitted the response better than linear ones in 81.8\% of segments \cite{vargascalixto2022nonlinear}; empirical dynamic modelling found causal FHR--UC links \cite{feng2023cardiotocography}; and a phase-coupling index between the two signals tracks deceleration depth \cite{mendis2025phase}. These models are fitted per record or per segment, most need gap-free data, and none is trained together with the outcome. Most deep models are trained on the outcome and classify the trace. A smaller line of work asks instead what the heart rate should do next. Melaet et al.\ trained a network on 548 labours with a healthy outcome to predict the FHR response from the uterine activity and the preceding heart rate, and read its prediction error as an abnormality score; on 43 recordings annotated minute by minute by three gynaecologists, it separated normal from pathological segments with an AUC of 0.96 \cite{melaet2024artificial}. De Vries et al.\ replaced the signal forecast with contrastive prediction of future latent representations, again conditioned on uterine activity \cite{devries2025conditional}; reconstruction-based anomaly detectors have been applied to CTU-UHB \cite{bertieaux2022cardiotocography}, and a masked transformer has been trained to inpaint and forecast the FHR \cite{engan2025fhrformer}. These models learn normality from healthy recordings and score departures from it against clinician annotations. None is trained together with the neonatal outcome, evaluated against umbilical pH, or combined with guideline knowledge, and the contribution of the contraction signal to their forecasts, which they assume by conditioning on it, has not been measured. In other clinical series, predicting the next values as an auxiliary task has improved the main prediction \cite{tomasev2019clinically}, and in CTG, pretraining on guideline features helped DeepCTG 2.0 learn from limited labels \cite{benmbarek2025deepctg}. The role of the contraction channel is also unsettled. In a cross-database study of six deep architectures, every model did better with FHR alone \cite{mendis2025crossdatabase}; in Oxford data the UC channel had to be set to zero in 76\% of recordings because of poor quality \cite{petrozziello2019multimodal}; and CTG-FRAME learns a bidirectional FHR--UC cross-attention \cite{tjondronegoro2026ctgframe} that tells the network the two signals interact, but not what to expect. A forecasting model can give the contraction a defined role, as context for the expected heart rate, and the contribution of that role can then be measured.

Liquid neural networks are built for this kind of driven, irregular dynamics. Liquid time-constant (LTC) networks make the time constant of each neuron depend on its input \cite{hasani2021ltc,lechner2020ncp}, and closed-form continuous-time (CfC) networks replace the ODE solver of LTC with a closed-form approximation that takes the elapsed time as an explicit argument \cite{hasani2022cfc}. Unlike recurrent models that decay their state towards a mean during gaps \cite{che2018recurrent} or integrate a learned differential equation \cite{chen2018neuralode,rubanova2019latentode}, a CfC cell moves its state by a learned, input-dependent amount of elapsed time. The idea has since been carried into state-space models \cite{hasani2023liquid}, the gated short convolutions of the LFM2 foundation models \cite{liquidai2025lfm2} and exactly parallelisable recurrences \cite{farsang2025lrcssm}, and into ECG analysis on a microcontroller \cite{huang2024efficient}. The only application to intrapartum CTG we found is the study of Lin et al.\ \cite{lin2026artificial}. They trained four predictors of fetal hypoxia on 20\,780 recordings from three hospitals, each a convolutional encoder followed by a CNN, Transformer, LSTM or CfC layer, on the last 40 minutes of FHR and UC at 1~Hz, with gaps filled by monotone cubic interpolation. For pH $<$ 7.10 or a low Apgar score, the CfC model reached an AUC of 0.714 on the internal test set and the LSTM model 0.716; on CTU-UHB, used as external data, they reached 0.724 and 0.730. In most architectures the model using FHR alone did better than the model using FHR and UC. The study is valuable for its scale and its comparison with 10\,571 clinician ratings, which all four networks outperformed. It also shows that a CfC used as a drop-in sequence layer on interpolated, uniformly sampled signals behaves like an LSTM: its continuous-time property is never used, the network classifies rather than forecasts, and no guideline knowledge enters the model. A liquid layer alone does not change the result; the way it is used does.

We propose CLiC-Net (Clinically-parameterised Liquid Coupling Network), which uses each of these properties and carries the forecasting idea into a model trained together with the outcome. A CfC core receives the FHR observed up to the previous 20-s step and the contraction around the current step, and forecasts the FHR of the step before it is seen. The forecasting task gives a training target at every step of every recording, about 180 per hour instead of one pH label, and its error, which we call the \emph{surprise}, measures how far the heart rate departs from the course the model expected. When the FHR drops out, the state is held and the elapsed time keeps growing, so the next update sees the real gap and no interpolated value is read. A clinical hypernetwork sets a time scale for every CfC unit and a gain for every input, so that maternal and labour factors can change the dynamics rather than only shift the final score. The classifier combines the learned dynamics with established CTG features and quantities derived from NG229, whose deceleration types also serve as an external check on the surprise.

We evaluate CLiC-Net on CTU-UHB against the NG229 category and a cross-attention deep model that fuses the same two signals, under one repeated record-level cross-validation protocol, and report discrimination, PR-AUC, calibration, decision curves and subgroups. We then ask what the forecast is made of, by removing, exchanging and time-shifting the contraction signal and by training a model without it. The model is never told what a deceleration is, yet its surprise picks out NG229 decelerations far better than a naive forecast does.

\section{Materials and methods}
\label{sec:methods}

\subsection{Data}
\label{sec:data}

We used the open CTU-UHB intrapartum CTG database \cite{chudacek2014ctu}: 552 recordings made at the University Hospital in Brno, Czech Republic, between 2010 and 2012, from singleton pregnancies of at least 36 weeks without known fetal anomalies. Each recording holds FHR and UC at 4~Hz, from a scalp electrode, Doppler ultrasound or both, and ends shortly before delivery. The outcome was umbilical artery pH $<$ 7.10, the level below which the risk of serious neonatal outcome rises steeply \cite{yeh2012relationship}; 56 neonates (10.1\%) were acidemic. The database is public and anonymised, so no further ethical approval was needed.

\subsection{Pre-processing}
\label{sec:preproc}

We analysed the last 60 minutes before delivery. FHR samples at or below 50 bpm or above 220 bpm, samples more than 25 bpm away from a 15-s rolling median, and 2~s around every gap were marked invalid; so were UC runs of zero lasting 30~s or more, which indicate a detached probe. Both signals were averaged to 1~Hz over their valid samples, and the valid fraction of each second was kept as a mask. After cleaning, the median recording had 74\% valid FHR, and UC was usable in 511 recordings. A binary channel marked the second stage of labour. Signals were standardised with statistics of the training records of each fold.

Eighteen clinical inputs known before birth were used: gestational age, maternal age, gravidity, parity, diabetes, hypertension, preeclampsia, prolonged rupture of membranes, pyrexia, meconium, non-cephalic presentation, induction, confirmed delay in labour, recording type (three indicators), whether the recording ended in the second stage, and the time spent in it. Missing values were set to zero with an indicator. As conventional expert knowledge we computed 44 CTG features covering baseline, variability, time in FHR ranges, accelerations, decelerations, contractions, the coupling of decelerations to contractions and signal quality.

\subsection{Guideline knowledge from NICE NG229}
\label{sec:nice}

NG229 grades four features of the hourly trace, namely contractions, baseline, variability and decelerations, as white, amber or red, combines the colours into a category (normal, suspicious or pathological) and links the category and the woman's risk factors to an action \cite{nice2022ng229}. Its logic is close to that of FIGO \cite{ayresdecampos2015figo}. We computed every definition directly from the last hour of each recording, which corresponds to one hourly review (Table~\ref{tab:nice}). The baseline is the mean FHR over a stable 10-min window outside accelerations and decelerations, and variability is the per-minute FHR range outside these events. A deceleration is a fall of more than 15 bpm below baseline lasting at least 15~s; its type follows from its timing relative to the associated contraction. The guideline already reads the FHR as a course with expected and unexpected departures. It does so with fixed thresholds; CLiC-Net learns what the heart rate should do next. Thresholds were set from signal distributions and example traces, never from the outcome, and the implementation was checked line by line against the guideline text. Three items of the guideline are handled differently from the rest. Acute bradycardia and a prolonged deceleration of 3 min or more share one rule, any deceleration lasting 180~s or longer, which is red and triggers the emergency action level. Hypertonus is measured as a contraction lasting 2 min or more but is not used in the colour, because with external tocodynamometry it fired in about 45\% of recordings. The sinusoidal pattern is not assessed. The categories are therefore an algorithmic reconstruction of NG229 from the signals, not a clinical reading, and we refer to them as the NG229 category in that sense.

\begin{table}[!htbp]
\centering
\caption{NICE NG229 definitions computed from the signals (recommendation numbers in brackets). The category is normal if all features are white, suspicious if exactly one is amber, and pathological if one is red or two or more are amber (recommendation 1.4.32).}
\label{tab:nice}
\small
\begin{tabular}{@{}p{0.17\textwidth}p{0.33\textwidth}p{0.42\textwidth}@{}}
\toprule
Feature & Amber & Red \\
\midrule
Contractions [1.4.12] & $\ge 5$ in 10 min & -- \\
Baseline [1.4.15, 1.4.37] & 100--109 bpm; rise $\ge 20$ bpm; undetermined & $<100$ or $>160$ bpm; rise $\ge 20$ bpm in active second stage \\
Variability [1.4.18] & $<5$ bpm for 30--50 min; $>25$ bpm for up to 10 min & $<5$ bpm for $>50$ min; $>25$ bpm for $>10$ min \\
Decelerations [1.4.24] & repetitive variable with concerning characteristics $<30$ min; non-repetitive concerning $>30$ min & repetitive concerning variable $>30$ min; any late deceleration; prolonged deceleration $\ge 3$ min \\
\bottomrule
\end{tabular}
\end{table}

Against the expert consensus annotations of the FHRMA database (66 records) \cite{houzedelaulnoit2019automated}, the 10-min baseline differed from the experts by 3.2 bpm on average, the baseline colour agreed in 95\% of cases, and decelerations were found with a recall of 0.86 and a precision of 0.59. The reconstruction therefore finds most expert decelerations and some that experts would not mark, which is one reason to read its category as an approximation of practice. On CTU-UHB, NG229 classified 260 recordings as normal, 46 as suspicious and 246 as pathological, with acidemia in 6\%, 17\% and 13\%.

NG229 plays three parts in this study. Its ordinal category is the comparator that approximates current practice. Twenty-five guideline quantities, among them the deceleration counts by type, the duration of concerning patterns, the four colours, the category and the action level, join the 44 CTG features as model inputs. Its deceleration types are the reference against which we test, after training, whether the model's surprise tracks guideline-defined events. They are derived from the same cleaned signal by rules whose detection was validated on FHRMA but whose typing by timing was not, so type-level results are exploratory. Most of the clinical inputs also correspond to NG229 risk factors (recommendations 1.3.2 and 1.3.8).

\subsection{CLiC-Net}
\label{sec:model}

\begin{figure}[!htbp]
\centering
\includegraphics[width=\textwidth,height=0.75\textheight,keepaspectratio]{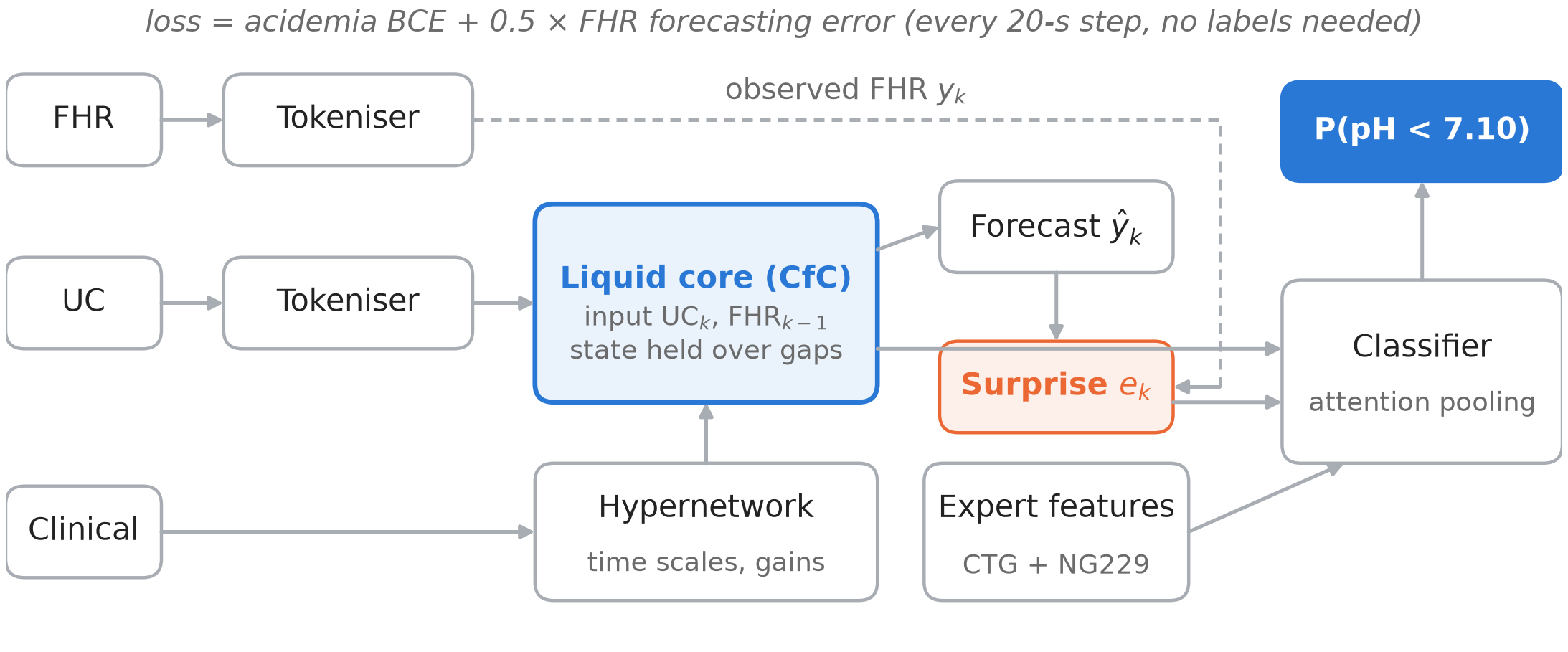}
\caption{CLiC-Net. FHR and UC are tokenised into 20-s steps. The liquid (CfC) core is driven by the UC token of step $k$ and the FHR observed up to step $k-1$, and forecasts the FHR of step $k$ before it is seen; the forecast error is the surprise. Steps without enough valid FHR do not update the state. A clinical hypernetwork sets per-patient time scales and input gains. The classifier pools state, surprise and FHR token over time and combines them with the expert CTG and NG229 features and the clinical context.}
\label{fig:architecture}
\end{figure}

The network is built around one question: given the heart rate so far and the contraction around this step, what should the FHR do next? Figure~\ref{fig:architecture} shows the components.

\paragraph{Tokens}
FHR, with its mask and the second-stage channel, and UC, with its mask, pass through separate convolutional stems with kernels of 5, 15 and 31~s and are reduced to 10-s tokens of dimension 32. Invalid seconds are set to zero first. A gated short convolution of width 3, the input-dependent block of LFM2 \cite{liquidai2025lfm2}, follows, and pairs of tokens are averaged into one FHR token $\vect{f}_k$ and one UC token $\vect{u}_k$ per 20-s step, $k = 1,\dots,180$. For each step we also keep the observed FHR summary $\vect{o}_k = (\bar{y}_k, y^{\min}_k, v_k)$: mean, minimum and valid fraction.

\begin{figure}[!htbp]
\centering
\includegraphics[width=\textwidth,height=0.55\textheight,keepaspectratio]{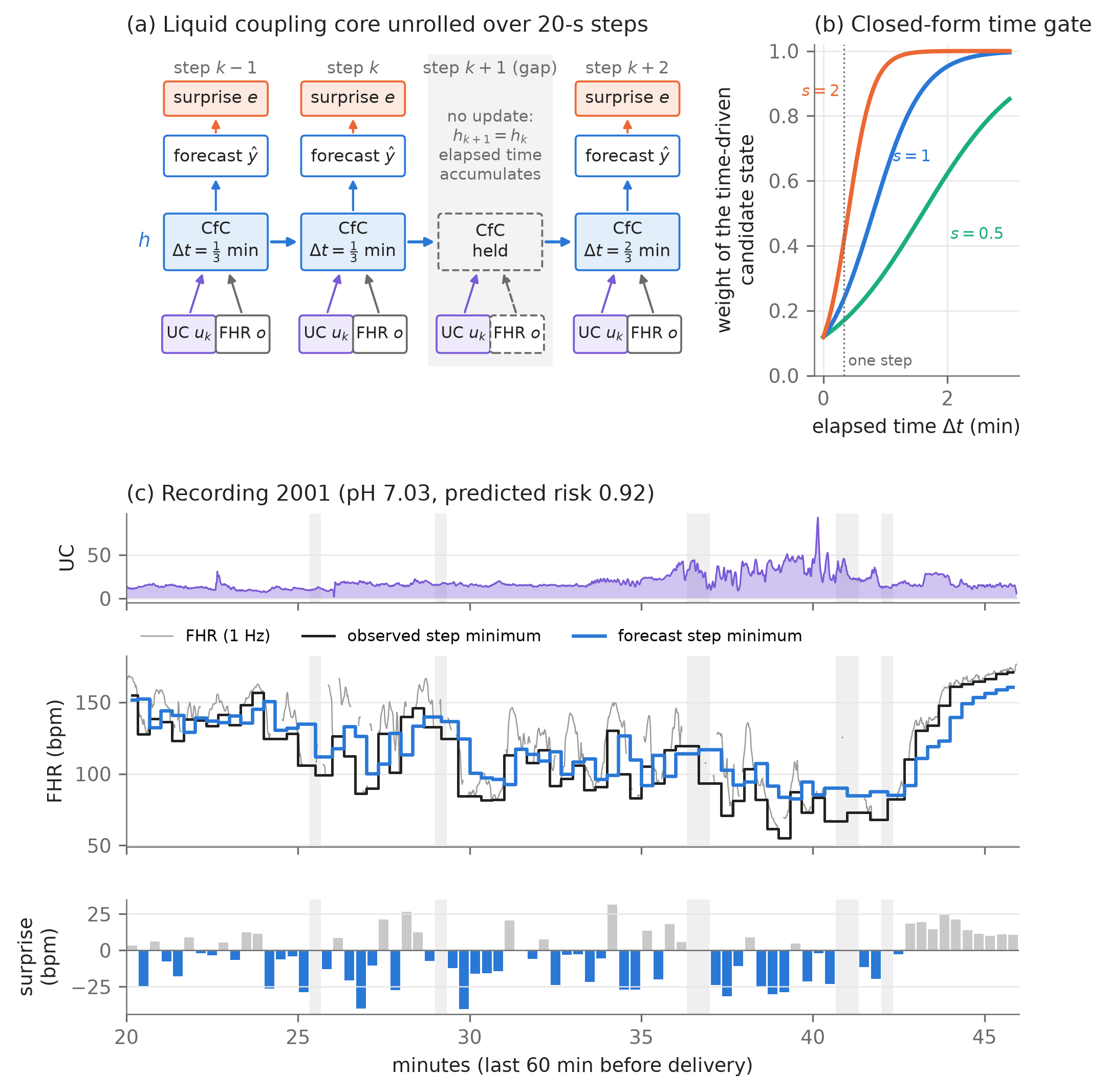}
\caption{How the liquid coupling core works. (a) The CfC core unrolled over 20-s steps. At each step the UC token and the last observed FHR drive the state; the state forecasts the FHR of the step before it is seen, and the forecast error is the surprise. In a step without enough valid FHR (grey) the state is held and the elapsed time accumulates, so the next update sees $\Delta t = 2/3$ min. (b) The closed-form time gate of Eq.~\eqref{eq:cfc} for one unit with illustrative parameters: the patient time scale $s$ set by the clinical hypernetwork shifts how fast elapsed time moves the state ($s > 1$ faster, $s < 1$ slower); the dotted line marks one step. (c) Recording 2001 (pH 7.03), scored by models that did not train on it: UC, observed and forecast FHR minimum per step, and the surprise (blue: FHR lower than forecast). Grey bands are steps in which the state was held.}
\label{fig:liquid}
\end{figure}

\paragraph{Liquid coupling core}
The core is a CfC cell \cite{hasani2022cfc} with 64 units, driven at step $k$ by
\begin{equation}
\vect{x}_k = \vect{\gamma} \odot W_x\,[\vect{u}_k;\, \vect{o}_{\ell(k)}],
\end{equation}
where $\vect{o}_{\ell(k)}$ is the summary of the last valid step before $k$ and $\vect{\gamma}$ is a patient-specific input gain. A backbone network $\vect{b}_k = \mathrm{MLP}([\vect{x}_k; \vect{h}_{k-1}])$ gives the closed-form update
\begin{equation}
\tilde{\vect{h}}_k = \big(1 - \sigma(\vect{a}_k \odot \vect{s}\,\Delta t_k + \vect{c}_k)\big) \odot \vect{g}_k + \sigma(\vect{a}_k \odot \vect{s}\,\Delta t_k + \vect{c}_k) \odot \vect{q}_k,
\label{eq:cfc}
\end{equation}
where $\vect{a}_k$ and $\vect{c}_k$ are linear heads and $\vect{g}_k$ and $\vect{q}_k$ are $\tanh$ heads of $\vect{b}_k$, $\Delta t_k$ is the time in minutes since the state was last updated, and $\vect{s}$ is a per-unit, per-patient time scale. The sigmoid gate moves the state between two candidates as time passes, at a rate that depends on the input: the closed-form version of a liquid time constant \cite{hasani2021ltc,hasani2022cfc}. Figure~\ref{fig:liquid} shows the core on a real recording.

\paragraph{Gaps}
A step updates the state only if at least 20\% of its FHR seconds are valid. Otherwise $\vect{h}_k = \vect{h}_{k-1}$ and $\Delta t$ grows by 1/3 min per step, so the next valid step sees the real elapsed time. The model never reads an interpolated FHR value.

\paragraph{Forecast and surprise}
A linear head forecasts the FHR mean and minimum of step $k$ from the state, $\hat{\vect{y}}_k = W_f \vect{h}_k$. At that point the state has seen FHR only up to the end of step $k-1$. The UC token of step $k$, built by centred convolutions, covers the contractions from 45~s before the step to 45~s after it. The prediction is therefore conditioned on the contraction around step $k$ rather than made in real time; we call it a forecast in this sense, as the expected heart rate of the step given its history and the contraction around it, and no FHR from step $k$ or later enters it. The surprise is its error,
\begin{equation}
\vect{e}_k = (\bar{y}_k, y^{\min}_k) - \hat{\vect{y}}_k .
\end{equation}
A negative surprise of the minimum means the FHR fell further than expected, the learned counterpart of an unexpectedly deep deceleration. The FHR enters the network standardised with the mean and standard deviation of the valid training FHR of each fold (about 135 and 21 bpm), so the forecast, its targets and the surprise are in units of that standard deviation; wherever a surprise or a forecast error is given in bpm, it has been multiplied back by the standard deviation.

\paragraph{Clinical hypernetwork}
The clinical inputs and their missing indicators are embedded by a two-layer MLP into a context $\vect{z}$, which a hypernetwork \cite{ha2017hypernetworks} maps to time scales and gains,
\begin{equation}
\vect{s} = \exp\!\big(\ln 4 \cdot \tanh(W_s \vect{z})\big), \qquad \vect{\gamma} = 1 + \tanh(W_\gamma \vect{z}).
\end{equation}
Each unit can thus run up to four times faster or slower for a given patient. Both heads start at zero, so the dynamics are shared across patients until the data argue otherwise.

\paragraph{Classifier}
At each valid step, state, surprise and FHR token are combined as $\vect{r}_k = \mathrm{GELU}(W_r\, \mathrm{LN}([\vect{h}_k; \vect{e}_k; \vect{f}_k]))$ and pooled by attention, $\vect{p} = \sum_k \alpha_k \vect{r}_k$. The 69 expert and guideline features, with missing indicators, are embedded into $\vect{m}$, and a two-layer head maps $[\vect{p}; \vect{z}; \vect{m}]$ to the logit of acidemia. The model has 96\,200 parameters.

\subsection{Training}
\label{sec:training}

The loss adds the forecasting error over all valid steps $\mathcal{V}$ to a class-weighted cross-entropy,
\begin{equation}
\mathcal{L} = \mathrm{BCE}_w(y, \hat{p}) + \frac{\lambda}{2|\mathcal{V}|} \sum_{k \in \mathcal{V}} \lVert \vect{e}_k \rVert^2, \qquad \lambda = 0.5 .
\end{equation}
The second term is the mean squared standardised error over the two targets, so its value is dimensionless; the forecast errors of Table~\ref{tab:uc} are this quantity on held-out records, and the RMSE of the minimum in bpm is obtained from the same errors by the conversion above. With 56 positive records, the second term matters: it gives about 180 targets per recording that need no label. We used AdamW \cite{loshchilov2019adamw} (learning rate $3\times10^{-4}$, weight decay $10^{-2}$), batches of 32, dropout 0.2 and up to 60 epochs, with random 50--60-min crops, $\pm3\%$ amplitude jitter and noise as augmentation. Within each fold, 20\% of the training records formed an inner validation split. The weights of the five consecutive epochs with the best mean inner-validation AUC were averaged \cite{izmailov2018swa}, three seeds were trained and their probabilities averaged \cite{lakshminarayanan2017ensembles}, and Platt scaling \cite{platt1999probabilistic} was fitted on the inner split. The number of units and $\lambda$ were chosen on inner-validation data only. We used PyTorch and the \texttt{ncps} CfC cell \cite{lechner2020ncp}.

\subsection{Comparators}
\label{sec:comparators}

Two comparators cover what a clinician and a deep-learning practitioner would each try first: the guideline category, and a network that fuses FHR and UC as parallel channels. Their settings are listed in Table~\ref{tab:hyper}.

\paragraph{NG229 category} The ordinal category of Section~\ref{sec:nice} (normal, suspicious, pathological) is used as the risk score. It involves no training and approximates a guideline reading of the trace, with the limits noted in Section~\ref{sec:nice}.

\paragraph{Cross-attention fusion} The deep comparator shares the CLiC-Net stems, the 10-s tokens and the clinical inputs, but couples FHR and UC by attention instead of a forecasting core. FHR and UC, with gaps linearly interpolated and the validity masks as extra channels, are tokenised with sinusoidal time encoding. FHR tokens attend to UC tokens, and UC tokens to FHR tokens, through four-head cross-attention. Each head adds a Gaussian bias over the lag between the two tokens, with a learned centre initialised at 30~s and a learned width initialised at 60~s, which encodes the delay of a late deceleration after the contraction peak. The merged sequence is attention-pooled. Each clinical variable becomes one token, and the mean clinical token is concatenated with the pooled signal before a two-layer head (late fusion). The model has 69\,770 parameters and is trained with the same class-weighted loss (without a forecasting term), optimiser, augmentation, inner validation and weight averaging as CLiC-Net, with one model per fold and without the expert features. The comparison changes the way the two signals are combined, but the two models also differ in gap handling, in the forecasting loss, in how the clinical inputs enter and in seed count, so it does not isolate the forecasting formulation; two of the differences, the three-seed ensemble and the expert features, favour CLiC-Net. The ablation of Section~\ref{sec:evaluation} provides the matched test of the forecasting loss.

\subsection{Evaluation}
\label{sec:evaluation}

All models used the same repeated stratified $5\times5$ cross-validation splits, at record level. Normalisation, imputation, model selection and calibration used training records only. Each record received one out-of-fold prediction per repeat, and the five were averaged. We report AUC and PR-AUC, the latter because one baby in ten is acidemic \cite{saito2015precision}, with 95\% CIs from 2000 stratified bootstrap samples, and compare models with the DeLong test \cite{delong1988comparing} and a paired bootstrap. Calibration was assessed with the Brier score, the expected calibration error (ECE), and calibration slope and intercept \cite{vancalster2019calibration}; clinical utility with decision curves between 5\% and 20\% risk \cite{vickers2006decision} and with the number of babies flagged at the sensitivity of the NG229 ``pathological'' category. Subgroup AUCs covered stage of labour, parity, induction, meconium and signal loss.

To see what the surprise captures, we took the first-repeat models, under which every record is scored by models that did not train on it, labelled each 20-s step with the NG229 deceleration types, with accelerations, or as quiet when no event overlapped it, and computed the step-level AUC of the negative surprise of the FHR minimum. The baseline was a naive forecast that repeats the minimum of the previous valid step. We also measured how attention was spread over time. For robustness, random 30--120-s bursts were removed from the test FHR until an extra 10--40\% of the hour was lost, and the signal-only versions of CLiC-Net and the cross-attention model, trained without clinical inputs or expert features, were re-scored. For the ablation, single-seed variants were trained on all 25 folds without the expert features, without the forecasting loss, without the clinical inputs, and with the state updated at every step, including steps without valid FHR, from the zero-filled tokens and with an elapsed time of one step.

To measure how much the forecast owes to the contraction signal, the first-repeat models were re-scored with the UC of each test record removed, exchanged with that of another record, or shifted in time by 2--10 min (five draws for the exchanged and shifted versions), overall and separately for steps that overlap a contraction or the 60~s after it. A further single-seed model was trained on all 25 folds without UC. Per-record forecast errors were compared with the Wilcoxon signed-rank test. Single-model performance was also compared across the 25 folds with the corrected resampled $t$-test \cite{nadeau2003inference}, which accounts for the overlap of training sets in repeated cross-validation.

\section{Results}
\label{sec:results}

\subsection{Discrimination}

\begin{figure}[!htbp]
\centering
\includegraphics[width=\textwidth]{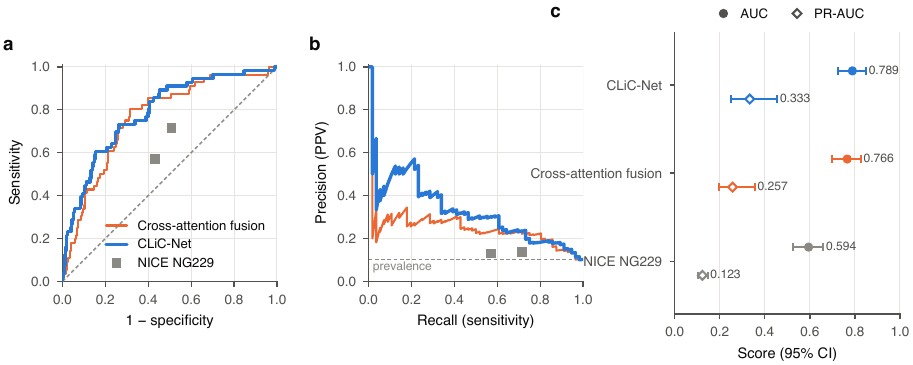}
\caption{Discrimination. (a) ROC and (b) precision--recall curves of CLiC-Net, the cross-attention model and the NG229 category (squares: operating points of the ``suspicious or worse'' and ``pathological'' categories). (c) AUC and PR-AUC with 95\% bootstrap CIs. Out-of-fold predictions averaged over five repeats.}
\label{fig:performance}
\end{figure}

CLiC-Net reached an AUC of 0.789 (95\% CI 0.724--0.849) and a PR-AUC of 0.333 (0.251--0.456), the highest of the three models (Table~\ref{tab:main}, Figure~\ref{fig:performance}). The cross-attention model, which sees the same signals and the same clinical inputs, reached 0.766 (0.700--0.827) and 0.257 (0.196--0.356); the AUC difference was not significant (DeLong $p = 0.32$) and the PR-AUC difference fell short of significance ($p = 0.078$). The two networks rank the whole cohort alike and differ at its top, where CLiC-Net's highest-risk recordings are more often truly acidemic: at 90\% specificity it found 41\% of acidemic babies (23 of 56, 95\% CI 27--57\%) against 34\% (19 of 56) (Table~\ref{tab:operating}). The NG229 category reached 0.594 and 0.123 (both $p < 0.001$ against CLiC-Net). Averaging the predictions of five repeats acts as an ensemble, and the confidence intervals and DeLong tests above treat the averaged predictions as fixed. For a single repeat, three seeds for CLiC-Net and one for the comparator, the AUC was 0.766 and 0.697 and the PR-AUC 0.314 and 0.229; over the 25 folds the differences were not significant with the corrected resampled $t$-test, which accounts for training variability (Table~\ref{tab:operating}). Under matched conditions, one seed and no expert features, the CLiC-Net variant of the ablation reached 0.778 and 0.325 against the comparator's 0.766 and 0.257 (Table~\ref{tab:ablation}).

\begin{table}[!htbp]
\centering
\caption{Prediction of umbilical artery pH $<$ 7.10 on CTU-UHB (552 recordings, 56 acidemic), repeated stratified $5\times5$ cross-validation. Out-of-fold predictions are averaged over the five repeats; 95\% CIs from 2000 stratified bootstrap samples. $p$-values compare each model with CLiC-Net: DeLong test for AUC, paired bootstrap for PR-AUC. Operating points and single-repeat AUCs are given in Table~\ref{tab:operating}.}
\label{tab:main}
\small
\setlength{\tabcolsep}{5pt}
\begin{tabular}{@{}lccll@{}}
\toprule
Model & \shortstack{AUC\\(95\% CI)} & \shortstack{PR-AUC\\(95\% CI)} & $p_\mathrm{AUC}$ & $p_\mathrm{PR}$ \\
\midrule
CLiC-Net (ours) & \shortstack{0.789\\(0.724--0.849)} & \shortstack{\textbf{0.333}\\(0.251--0.456)} & -- & -- \\[4pt]
Cross-attention fusion & \shortstack{0.766\\(0.700--0.827)} & \shortstack{0.257\\(0.196--0.356)} & 0.318 & 0.078 \\[4pt]
NICE NG229 category & \shortstack{0.594\\(0.526--0.660)} & \shortstack{0.123\\(0.105--0.147)} & $<$0.001 & $<$0.001 \\
\bottomrule
\end{tabular}
\end{table}

\subsection{Calibration and clinical utility}

\begin{figure}[!htbp]
\centering
\includegraphics[width=\textwidth]{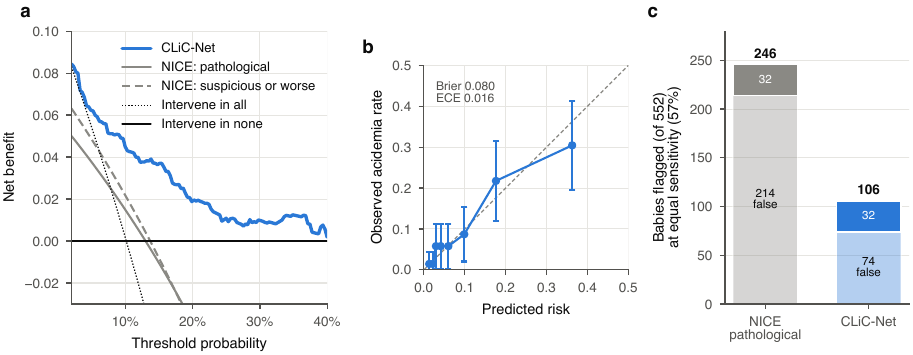}
\caption{Clinical utility. (a) Decision curves over thresholds of 2--40\% (the pre-specified range is 5--20\%): net benefit of CLiC-Net, of acting on the NG229 ``pathological'' or ``suspicious or worse'' category, and of intervening for all or none. (b) Reliability diagram of the calibrated risks (eight quantile bins, 95\% CIs). (c) Babies flagged at the sensitivity of the NG229 ``pathological'' category (57\%): each finds 32 acidemic babies (21 in common); NG229 raises 214 false alarms, CLiC-Net 74.}
\label{fig:utility}
\end{figure}

Within this cohort the calibrated risks matched the observed rates (Figure~\ref{fig:utility}b): Brier score 0.080 against 0.091 for predicting the prevalence for everyone, ECE 0.016, slope 0.91 (95\% CI 0.68--1.19), intercept $-0.14$ ($-0.59$ to $0.34$), and a mean predicted risk equal to the prevalence, 0.101. The net benefit of CLiC-Net was higher than that of acting on the NG229 ``pathological'' category, and higher than treating everyone, at every threshold from 5\% to 20\% (Figure~\ref{fig:utility}a); at 10\% it was 0.045, against 0.015 and 0.002. At a threshold matched post hoc to the sensitivity of the ``pathological'' category, 57\%, NG229 flagged 246 of the 552 babies (95\% CI 223--270) and CLiC-Net flagged 106 (74--174), raising specificity from 57\% to 85\% (72--91\%) and the share of flagged babies who were acidemic from 13\% (10--16\%) to 30\% (20--39\%) (Figure~\ref{fig:utility}c). Each found 32 acidemic babies, 21 of them the same ones, and CLiC-Net raised 140 fewer alarms. The two readings overlap on 50 of the false alarms, so the model does not simply reproduce the guideline with a stricter threshold.

\subsection{Subgroups}

The AUC ranged from 0.66 to 0.84 across subgroups and was above that of NG229 in each (Table~\ref{tab:subgroups}, Figure~\ref{fig:subgroups}). It was lowest for the 46 recordings that ended in the first stage of labour, only 13 of them acidemic (0.662, 95\% CI 0.480--0.823), and for recordings with above-median signal loss (0.736).

\begin{table}[!htbp]
\centering
\caption{Subgroup performance of CLiC-Net (AUC with 95\% bootstrap CI) and of the NG229 category.}
\label{tab:subgroups}
\small
\begin{tabular}{@{}lrrcc@{}}
\toprule
Subgroup & $n$ & Acid. & CLiC-Net AUC (95\% CI) & NICE \\
\midrule
All & 552 & 56 & 0.789 (0.724--0.849) & 0.594 \\
Second stage at end & 506 & 43 & 0.794 (0.715--0.859) & 0.577 \\
First stage at end & 46 & 13 & 0.662 (0.480--0.823) & 0.617 \\
Nulliparous & 376 & 46 & 0.765 (0.693--0.830) & 0.578 \\
Parous & 176 & 10 & 0.842 (0.704--0.954) & 0.635 \\
Induced labour & 217 & 19 & 0.810 (0.687--0.907) & 0.699 \\
Spontaneous labour & 335 & 37 & 0.773 (0.697--0.846) & 0.541 \\
Meconium & 64 & 7 & 0.835 (0.689--0.955) & 0.716 \\
FHR loss $<$ median & 275 & 16 & 0.791 (0.646--0.917) & 0.604 \\
FHR loss $\ge$ median & 277 & 40 & 0.736 (0.647--0.811) & 0.601 \\
\bottomrule
\end{tabular}
\end{table}

\subsection{What the surprise captures}

\begin{figure}[!htbp]
\centering
\includegraphics[width=\textwidth]{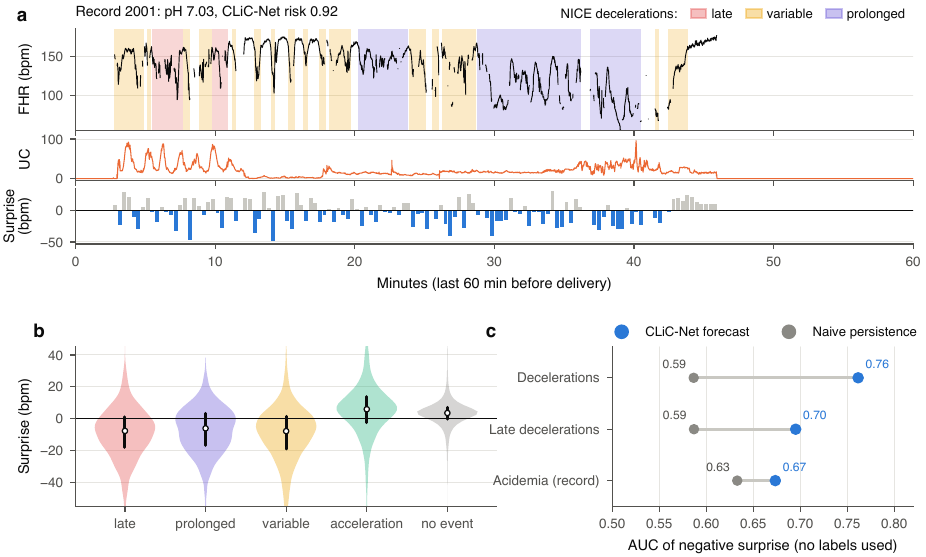}
\caption{What the surprise captures. (a) Recording 2001 (pH 7.03, risk 0.92): FHR with NG229 decelerations, UC, and the surprise of the FHR minimum per 20-s step (blue: FHR lower than forecast). (b) Distribution of the surprise by NG229 event type. (c) AUC of the negative surprise for detecting deceleration steps, late-deceleration steps and acidemic records, for the CLiC-Net forecast and a naive persistence forecast; no labels were used.}
\label{fig:interp}
\end{figure}

During every NG229 deceleration type the surprise of the FHR minimum was negative on average: $-8.8$ bpm for late, $-7.1$ for prolonged, $-9.7$ for variable and $-11.7$ for early decelerations. During accelerations it was $+5.3$ bpm and during quiet steps $+3.2$ bpm (Figure~\ref{fig:interp}b). A surprise below $-10$ bpm occurred in 41--50\% of deceleration steps and in 6\% of quiet ones. As a detector of deceleration steps, the negative surprise reached an AUC of 0.762 (late decelerations alone: 0.695); the naive forecast reached 0.587 (Figure~\ref{fig:interp}c), with a larger forecasting error (RMSE 14.3 against 15.8 bpm). The model was never told what a deceleration is; it flags the steps in which the heart rate falls below its expected course, which is how decelerations are defined. Averaged over a recording, the negative surprise alone predicted acidemia with an AUC of 0.673 (naive: 0.633). On an acidemic recording, repeated decelerations appear as runs of negative surprise (Figure~\ref{fig:interp}a).

Attention, by contrast, was spread almost evenly over the valid steps (median normalised entropy 0.994) and was not drawn to decelerations (enrichment 0.95--1.05). We therefore read the surprise, not the attention weights, as the interpretable output of the model. How much of the risk score rests on it was not measured directly; removing the forecasting loss changed the AUC by 0.015 (Section~\ref{sec:results}, Ablation).

The forecast makes modest use of the contraction signal, mostly around contractions (Table~\ref{tab:uc}). Removing a record's UC, exchanging it with another record's, or shifting it in time raised the forecast error in 60--77\% of records ($p < 0.001$), by 2.8--4.0\% within contractions and the 60~s after them and by 0.9--1.6\% elsewhere; the time shift, which keeps a record's own contractions and only moves them, had the largest effect overall and near contractions. With the correct timing the model expected a lower heart rate during early and variable decelerations, by up to 1.2~bpm (Table~\ref{tab:ucdecel}). Under no perturbation did the detection of decelerations by the surprise or the prediction of acidemia fall; the deceleration AUC rose slightly, by 0.002--0.009, and the acidemia AUC stayed within 0.007. A model trained without UC detected decelerations slightly better (AUC 0.767 against 0.756) and predicted acidemia equally well (0.781 against 0.776, $p = 0.67$). The forecast uses the timing of contractions; it does not depend on it. What the surprise reads is the heart rate's departure from its own expected course.

\begin{table}[!htbp]
\centering
\caption{What the forecast owes to the contraction signal. First-repeat CLiC-Net models re-scored with the UC of the test records intact, removed, exchanged between records or shifted in time by 2--10 min (means over five draws), and a single-seed model trained without UC compared with the identical model trained with it (in parentheses). Forecast error is the mean squared error of the standardised forecast over the two targets (Section~\ref{sec:training}; one unit is one standard deviation of the FHR, about 21 bpm), so the intact value corresponds to an RMSE of 14.3 bpm for the minimum. The acidemia AUC of the four test-time columns is that of the first repeat alone, without the averaging over repeats behind Table~\ref{tab:main}; ``near'' steps overlap a contraction or the 60~s after it (48\% of valid steps). The increases in forecast error of the four test-time columns have Wilcoxon $p < 0.001$ over records; the model trained without UC is worse per record in the first repeat ($p < 0.001$) but not significantly per fold (15 of 25 folds, $p = 0.11$). Values come from a re-scoring run and may differ from those of the text by 0.001.}
\label{tab:uc}
\footnotesize
\setlength{\tabcolsep}{3.5pt}
\begin{tabular}{@{}lccccc@{}}
\toprule
 & \multicolumn{4}{c}{UC at test time} & \shortstack{Trained\\without UC} \\
\cmidrule(lr){2-5}
 & Intact & Removed & Exchanged & Shifted & \\
\midrule
Forecast error, all steps & 0.427 & $+1.6\%$ & $+2.4\%$ & $+2.5\%$ & $+1.2\%$ \\
\quad near contractions & 0.405 & $+2.8\%$ & $+3.6\%$ & $+4.0\%$ & -- \\
\quad away from contractions & 0.435 & $+0.9\%$ & $+1.6\%$ & $+1.5\%$ & -- \\
Surprise $\to$ decelerations (AUC) & 0.761 & 0.770 & 0.763 & 0.764 & 0.767 (0.756) \\
Record surprise $\to$ pH (AUC) & 0.673 & 0.661 & 0.667 & 0.665 & 0.670 (0.669) \\
Acidemia AUC & 0.732 & 0.738 & 0.739 & 0.732 & 0.781 (0.776) \\
\bottomrule
\end{tabular}
\end{table}

\subsection{Clinical parameterisation}

The clinical inputs in CTU-UHB carry almost no information about acidemia: their univariate AUCs lie between 0.50 and 0.58, and adding them as main effects to a logistic regression on the signal-only CLiC-Net risk score lowered its cross-validated AUC from 0.780 to 0.756. The hypernetwork behaved accordingly. In the saved single-seed models without expert features, on which this diagnostic was run, learned time scales stayed close to one (median 1.01, 5th--95th percentile 0.94--1.10) and were not associated with acidemia (Spearman $\rho = 0.006$, $p = 0.89$). The mechanism is in place; the data give it little to learn from.

\subsection{Robustness to signal loss}

With up to 40\% extra FHR loss, the signal-only CLiC-Net lost 0.02 AUC (0.726 to 0.705, mean of three draws), and the signal-only cross-attention model stayed between 0.713 and 0.748 (Figure~\ref{fig:robustness}). Both degraded gracefully, and neither was clearly more robust.

\subsection{Ablation}

\begin{figure}[!htbp]
\centering
\includegraphics[width=\textwidth]{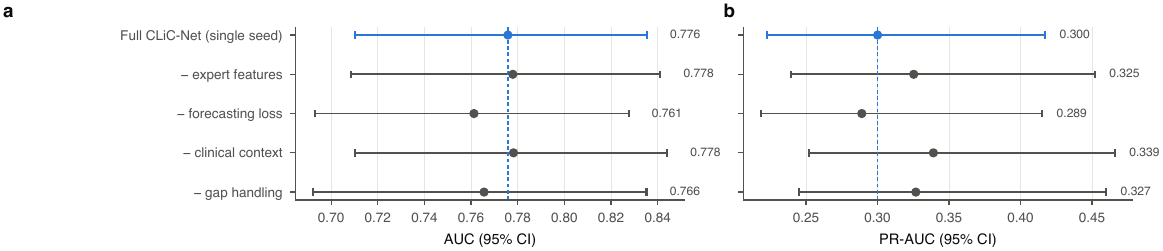}
\caption{Ablation: (a) AUC and (b) PR-AUC with 95\% CIs for the full single-seed model and each variant. The dashed line marks the full model.}
\label{fig:ablation}
\end{figure}

Each variant removes one component and is trained with a single seed, so it is compared with the single-seed full model rather than with the ensemble (Table~\ref{tab:ablation}, Figure~\ref{fig:ablation}). The full single-seed model reached an AUC of 0.776 and a PR-AUC of 0.300. Removing the forecasting loss caused the largest drop, to 0.761 and 0.289, and removing gap handling the second largest, to an AUC of 0.766. Removing the expert features or the clinical context left the AUC unchanged (0.778 in both cases) and raised the PR-AUC (0.325 and 0.339). No difference was significant (all $p \ge 0.24$), and all lie within the spread between cross-validation repeats of a single-seed model (SD 0.05). On PR-AUC, three of the four variants scored higher than the full model. The ablation therefore does not identify a source of gain; the forecasting loss shows the largest and the only consistent trend.

\begin{table}[!htbp]
\centering
\caption{Ablation. Each variant removes one component of CLiC-Net and is trained with one seed on the same $5\times5$ folds. DeLong $p$ against the full single-seed model.}
\label{tab:ablation}
\small
\setlength{\tabcolsep}{4pt}
\begin{tabular}{@{}lccc@{}}
\toprule
Variant & AUC (95\% CI) & PR-AUC (95\% CI) & $p$ \\
\midrule
Full model (single seed) & 0.776 (0.710--0.835) & 0.300 (0.223--0.417) & -- \\
$-$ expert features & 0.778 (0.709--0.841) & 0.325 (0.239--0.452) & 0.881 \\
$-$ forecasting loss & 0.761 (0.693--0.828) & 0.289 (0.218--0.415) & 0.246 \\
$-$ clinical context & 0.778 (0.710--0.844) & 0.339 (0.252--0.466) & 0.868 \\
$-$ gap handling & 0.766 (0.692--0.835) & 0.327 (0.245--0.460) & 0.428 \\
\bottomrule
\end{tabular}
\end{table}

\section{Discussion}
\label{sec:discussion}

We asked whether a network that learns to forecast the fetal heart rate, and reads the deviation from its forecast, can predict acidemia better and explain itself better than models that classify the trace directly. On CTU-UHB the answer is a qualified yes. Against a network that fuses the same signals by attention, CLiC-Net ranked the cohort at least as well (AUC 0.789 against 0.766, $p = 0.32$) and was more precise among the babies it ranked as high risk (PR-AUC 0.333 against 0.257, $p = 0.078$); with 56 positive cases neither difference reached significance. At the sensitivity of the NG229 ``pathological'' category it flagged 106 instead of 246 babies, so the share of flagged babies who were acidemic rose from 13\% (32 of 246; 95\% CI 10--16\%) to 30\% (32 of 106; 20--39\%). The forecasting model also produced a quantity that neither a fusion network nor a guideline offers: a step-by-step measure of how far the heart rate departed from its expected course.

\subsection{What the network learned about the fetal heart rate}

The surprise was not trained to find anything. It is the error of a forecast whose only targets were the next 20 seconds of FHR, so its pattern across the NG229 event types shows what the core learned. During all four deceleration types the minimum fell below the forecast, by 7 to 12 bpm on average; a surprise below $-10$ bpm occurred in 41--50\% of deceleration steps against 6\% of quiet ones; and as a detector of decelerations the surprise reached an AUC of 0.762 against 0.587 for a naive forecast. The gain over the naive forecast comes from learned heart-rate dynamics, since a model trained without any contraction signal detected decelerations at least as well. The core learned what a labouring fetal heart rate normally does from one step to the next. A deceleration is what it does not normally do.

Contractions refine this expectation rather than drive it, and their effect is confined to the minutes around contractions, where the signal has content. The forecast error rose two to three times more within contractions and the minute after them than elsewhere, moving a record's own contractions in time hurt more than removing them, and with the correct timing the model expected a lower heart rate during early decelerations, which by definition mirror the contraction in time, and during variable decelerations. The effect was about one beat per minute against surprises of about ten, and it was not measurable for late decelerations, the pattern that matters most clinically. Two earlier studies found that adding UC as a parallel channel did not help deep models \cite{mendis2025crossdatabase,lin2026artificial}. Here UC was given a defined role in the dynamics and its contribution was measured directly, and the answer is the same in direction and small in size. The contraction signal of CTU-UHB is external tocodynamometry, unusable in 41 recordings, which may set the ceiling; what the heart rate itself carries is larger.

Two details deserve care. First, the largest mean surprise occurred during early decelerations ($-11.7$ bpm), which are considered benign. They covered only 0.2\% of the recorded time, so the model saw too few to learn them, and the surprise marks them as unusual rather than as dangerous. Second, late decelerations were detected less well than decelerations overall (AUC 0.695 against 0.762); they are often shallow and slow in onset, so each 20-s step departs little from the step before it, and late decelerations shallower than 15 bpm are not in the reference at all. Both details rest on rule-based typing that was not validated against experts. The surprise measures departure from the expected course. It is not, by itself, a measure of harm.

The link to harm appears at the level of the recording. Averaged over the hour, the negative surprise alone separated acidemic from normal babies with an AUC of 0.673. Physiologically, the healthy fetus adapts to repeated contractions without hypotension, and the response changes when anaerobic reserve fails and cardiac output can no longer be maintained \cite{lear2018peripheral}. Warrick et al.\ found that hypoxic fetuses had stronger and more delayed heart-rate responses than normal fetuses \cite{warrick2009identification}. A heart rate that repeatedly falls further than its own course predicts is consistent with that finding, although an AUC of 0.673 is a weak signal on its own. The attention weights were nearly uniform over the hour, so the pooling reduces to an average of the step representations over time, which fits the finding that the cumulative area of decelerations is among the strongest FHR predictors of acidemia \cite{cahill2018prospective}.

The patient-specific time scales did not move from one (median 1.01, 5th--95th percentile 0.94--1.10), and the ablation without clinical context lost nothing. In CTU-UHB the clinical variables carry almost no information about acidemia, so this tells us more about the data than about the fetus. Whether risk factors such as growth restriction, which reduce anaerobic reserve \cite{lear2018peripheral}, change the time course of the heart rate remains open.

\subsection{Where the clinical gain comes from}

The gain over the cross-attention model did not come from overall ranking, where the two differ little, but from the top of the risk scale: at 90\% specificity CLiC-Net found 41\% of acidemic babies and the cross-attention model 34\%. The two networks see the same signals and the same clinical inputs, but they differ in more than how FHR and UC are combined (Section~\ref{sec:comparators}), so the gain cannot be attributed to the forecasting formulation alone; the matched ablation without the forecasting loss points in that direction without reaching significance. For intrapartum monitoring the errors that matter are the false alarms. Continuous CTG increases caesarean and instrumental births without reducing cerebral palsy \cite{alfirevic2017cochrane}, and abnormal patterns have a false-positive rate of 99.8\% for cerebral palsy \cite{nelson1996uncertain}. A decision aid that raises fewer alarms at the same sensitivity addresses that problem directly. Raising the positive predictive value of an alarm from 13\% to 30\% at a threshold matched post hoc to the sensitivity of NG229 is the kind of change that could alter how clinicians respond to an alarm, although only a prospective study can show it.

The ablation does not locate the source of the gain with confidence. Removing the forecasting loss caused the largest drop in AUC and removing the expert features or the clinical context caused none, but no difference was significant and three variants scored higher on PR-AUC. The forecasting loss is the one component with a consistent trend, and the trend has precedent. In acute kidney injury, predicting future laboratory values as an auxiliary task improved the main prediction \cite{tomasev2019clinically}, and in CTG, pretraining a network to predict acidemia-related features helped DeepCTG 2.0 learn from limited labels \cite{benmbarek2025deepctg}. Forecasting the FHR gives CLiC-Net about 180 targets per recording when only 56 recordings are positive.

\subsection{Comparison with previous work}

Our AUC is internal to CTU-UHB and cannot be ranked directly against external results on the same database. With that caveat, the reference points are informative. Models trained on large external cohorts reach AUCs of 0.72 to 0.76 on CTU-UHB at pH $<$ 7.05 \cite{mccoy2025intrapartum}, and the CNN, LSTM and CfC models of Lin et al.\ reach 0.72 to 0.73 for pH $<$ 7.10 or a low Apgar score \cite{lin2026artificial}. The system-identification approach of Warrick et al.\ detected half of pathological cases at a 7.5\% false-positive rate in a private cohort \cite{warrick2010classification}. OxSys~1.5 detected 43\% of severe compromise at a 14\% false-positive rate in 22\,790 births \cite{georgieva2017computerized}. At the post hoc operating point above, a false-positive rate of 15\%, CLiC-Net detected 57\% of acidemic babies. Outcomes, cohorts and protocols differ, so these figures place our result in the range of established systems rather than above them.

The closest work is the forecasting model of Melaet et al.\ and its contrastive successor \cite{melaet2024artificial,devries2025conditional}. They too predict the heart rate from uterine activity and its own past and read the prediction error as a sign of compromise, and against clinician annotations of 43 private recordings the error scored events with an AUC of 0.96. Our surprise is the same kind of quantity, and its AUC of 0.762 is not comparable with that figure: the reference differs (expert minute-level FIGO classes there, an algorithmic reconstruction of NG229 deceleration types on all 552 recordings here), as do the cohorts and the training sets, healthy outcomes only there and every recording here. Three things are new in our design. The forecaster is trained together with the outcome, so the network that learns the expected heart rate is the one that predicts umbilical pH, and the surprise enters that prediction as a feature instead of standing alone as the score. The evaluation is against the neonatal outcome on open data, with PR-AUC, calibration and decision curves. And the role of the contraction, which the earlier models assume by conditioning on uterine activity, is measured directly, and turns out to be small on this database.

What distinguishes CLiC-Net from the classifiers above is less its accuracy than its structure. Lin et al.\ used a CfC layer as a drop-in sequence encoder on interpolated signals, and it behaved like an LSTM \cite{lin2026artificial}. Warrick et al.\ modelled the heart rate explicitly as a response to uterine pressure, but linearly and record by record, and fed the parameters to a separate classifier \cite{warrick2009identification,warrick2010classification}. CLiC-Net keeps the idea of that work, that the heart rate should be modelled and not only classified, and adds the end-to-end training of deep models: one nonlinear forecasting model, learned across the population, that sees the real time between observations and is trained together with the outcome. Our measurements add a qualification to the system-identification view: on CTU-UHB, most of what can be forecast lies in the heart rate's own course, and the contraction adds a small, well-placed correction.

\subsection{Guideline knowledge and learned dynamics}

The NG229 category reached an AUC of 0.594, and its acidemia rate was not even monotonic: 6\% in normal, 17\% in suspicious and 13\% in pathological traces. Rule-based interpretation, by eye or by computer, has not improved outcomes in trials \cite{brocklehurst2017infant,nunes2017central}. Part of the weakness here is ours: the reconstruction's deceleration precision of 0.59, and the rule of the 2025 amendment that any late deceleration is red, make it fire more often than clinicians reading NICE do, who reached 87\% sensitivity at 71\% specificity in a recent case--control study \cite{fogelberg2026remodeled} against 57\% and 57\% here. The guideline describes the right physiology. Its definitions describe departures of the heart rate from its baseline, their depth, their duration and their timing, and the surprise measures a related quantity without being told any of the definitions. The guideline's weakness is the compression of that physiology into three categories with fixed thresholds. In our study the guideline did two things a category cannot. Its deceleration types provided a rule-based reference, derived from the same signal, against which the surprise could be checked, and its quantities entered the model as features. In the ablation those features added little on top of the learned dynamics, which suggests that the dynamics already carry much of what the guideline measures.

\subsection{Limitations}

The analysis covers the last hour before delivery, a window that is unknown in real time and is anchored to the outcome, and clinicians acted on the trace during that hour, so a pathological pattern may have caused the delivery that ended the recording; the net benefit reported here therefore does not estimate the benefit of acting on the model during labour. All results come from 552 recordings of one hospital, with 56 acidemic babies; confidence intervals are wide, and there is no external validation, and no sensitivity analysis at pH $<$ 7.05 or with base deficit was run. The model was designed and evaluated on the same database: the configuration was chosen among about twenty variants, all judged on inner-validation data, and some optimism remains possible. The reported AUC averages the out-of-fold predictions of five repeats, which acts as an ensemble; for a single trained model the AUC was 0.766. The UC tokens use centred convolutions, so a real-time version would need causal ones; the model trained without UC, which is causal, performed the same. The contribution of the contraction signal was measured on external tocodynamometry of variable quality, and intrauterine pressure recordings might change it. Under added signal loss the continuous-time core did not degrade less than an attention model, so gap handling is a design choice that avoids reading invented values, not a demonstrated advantage. The artefact rule that removes samples more than 25 bpm from a 15-s rolling median may remove the steepest part of abrupt variable decelerations, and Doppler recordings in the second stage can pick up the maternal heart rate; neither was quantified. Recordings mix scalp-electrode and Doppler signals, the deceleration typing of the NG229 reconstruction was not validated against experts, and the 46 recordings that ended in the first stage, with 28\% acidemic, are likely to be operative deliveries for suspected compromise. Clinical use would require predictions throughout labour at a fixed horizon. Umbilical pH is a surrogate for the outcomes that matter most, and CTU-UHB contains no ethnic or socioeconomic data, so fairness could not be assessed.

\section{Conclusion}
\label{sec:conclusion}

A liquid network that forecasts the fetal heart rate predicted acidemia at least as well as a network that fuses the same signals by attention, with a higher precision among high-risk babies that did not reach significance, and raised far fewer alarms than a reconstructed NG229 category at equal sensitivity. Its forecast error, learned without labels, recovered guideline-defined decelerations and offers a physiological reading alongside the score. Contractions sharpened the forecast around contractions, but the heart rate's own course carried it. Modelling what the fetal heart rate should do next changes what a network can tell us.

The design also answers two questions that earlier work left open. Giving the contraction signal a defined role, as context for the expected heart rate, let us measure its contribution: on CTU-UHB it refines the forecast around contractions and adds little beyond that, which is consistent with the cross-database and multicentre findings that a parallel UC channel does not help \cite{mendis2025crossdatabase,lin2026artificial}, and it tells future work where a better contraction signal would matter. And a liquid network earns its place through what its continuous-time state makes possible: a state that advances by the real elapsed time, holds through gaps, and leaves a readable trace of the heart rate's own course.

Validation on independent cohorts comes next, with the model run continuously during labour instead of on the last hour, which requires causal contraction tokens. The patient-specific dynamics also need data in which maternal and fetal risk factors are recorded in enough detail to test whether they change the course of the heart rate.

\section*{CRediT authorship contribution statement}
\textbf{Negar Bakhtiari Nia:} Conceptualization, Investigation, Validation, Writing -- review and editing. \textbf{Mostafa Khosh Chehreh:} Conceptualization, Methodology, Software, Formal analysis, Visualization, Writing -- original draft, Writing -- review and editing. \textbf{Ehsan Pouryousefzadeh:} Methodology, Validation, Writing -- review and editing.

\section*{Funding}
This research did not receive any specific grant from funding agencies in the public, commercial, or not-for-profit sectors.

\section*{Data availability}
The CTU-UHB database is openly available on PhysioNet at \url{https://physionet.org/content/ctu-uhb-ctgdb/1.0.0/}. The code, trained models and out-of-fold predictions will be made available on acceptance.

\section*{Declaration of competing interest}
The authors declare that they have no known competing financial interests or personal relationships that could have appeared to influence the work reported in this paper.

\bibliographystyle{elsarticle-num}
\bibliography{references}

\appendix
\section{Supplementary results}
\label{app:supp}

\begin{table}[h]
\centering
\caption{Operating points and single-model performance. Single-repeat values are the mean $\pm$ SD of the AUC and PR-AUC of the five repeats, each computed from one out-of-fold prediction per record; they show the performance of a single trained model, without the ensemble effect of averaging over repeats. With the corrected resampled $t$-test on the 25 per-fold differences \cite{nadeau2003inference}, CLiC-Net minus cross-attention was $+0.036$ in AUC ($p = 0.26$) and $+0.067$ in PR-AUC ($p = 0.21$). The NG229 category involves no training.}
\label{tab:operating}
\small
\setlength{\tabcolsep}{4pt}
\begin{tabular}{@{}lcccc@{}}
\toprule
Model & \shortstack{Sens.\ at\\spec.\ 90\%} & \shortstack{Spec.\ at\\sens.\ 80\%} & \shortstack{Single-repeat\\AUC} & \shortstack{Single-repeat\\PR-AUC} \\
\midrule
CLiC-Net (ours) & 0.41 & 0.60 & 0.766 $\pm$ 0.021 & 0.314 $\pm$ 0.044 \\
\shortstack[l]{Cross-attention\\fusion} & 0.34 & 0.69 & 0.697 $\pm$ 0.027 & 0.229 $\pm$ 0.037 \\
NG229 category & -- & -- & 0.594 & 0.123 \\
\bottomrule
\end{tabular}
\end{table}

\begin{table}[!htbp]
\centering
\caption{Effect of the contraction timing on the expected FHR minimum, by NG229 step type. $\Delta$ is the forecast of the FHR minimum with the UC removed, or shifted in time by 2--10 min, minus the forecast with the intact UC, in bpm; $\Delta > 0$ means that with the correct contractions the model expected a lower heart rate. Wilcoxon $p$ over records and the share of records with $\Delta > 0$ in parentheses. First-repeat models; the ``removed'' contrast includes a small level shift that also appears in accelerations and quiet steps.}
\label{tab:ucdecel}
\footnotesize
\setlength{\tabcolsep}{3pt}
\begin{tabular}{@{}lrrll@{}}
\toprule
Step type & \shortstack{Observed\\min.\ (bpm)} & \shortstack{Surprise\\(bpm)} & $\Delta$ vs removed & $\Delta$ vs shifted \\
\midrule
Late decel.\ & 107.1 & $-8.8$ & $+0.81$ ($<$0.001, 72\%) & $+0.21$ (0.11, 55\%) \\
Variable decel.\ & 105.5 & $-9.7$ & $+0.75$ ($<$0.001, 75\%) & $+0.24$ ($<$0.001, 61\%) \\
Prolonged decel.\ & 102.1 & $-7.1$ & $+0.40$ ($<$0.001, 61\%) & $-0.04$ (0.32) \\
Early decel.\ & 103.6 & $-11.7$ & $+1.96$ ($<$0.001, 88\%) & $+1.16$ ($<$0.001, 72\%) \\
Acceleration & 136.5 & $+5.3$ & $+0.50$ ($<$0.001, 63\%) & $+0.09$ (0.16) \\
Quiet & 133.2 & $+3.2$ & $+0.19$ ($<$0.001, 56\%) & $-0.22$ ($<$0.001, 17\%) \\
\bottomrule
\end{tabular}
\end{table}

\begin{table}[!htbp]
\centering
\caption{Settings of all models. All neural models used AdamW (learning rate $3\times10^{-4}$, weight decay $10^{-2}$), batches of 32, dropout 0.2, gradient clipping at 1.0, at most 60 epochs, random 50--60-min crops with $\pm3\%$ amplitude jitter and noise, a stratified 20\% inner validation split, averaging of the weights of the best five consecutive epochs, and Platt scaling on the inner split.}
\label{tab:hyper}
\small
\begin{tabular}{@{}p{0.22\textwidth}p{0.72\textwidth}@{}}
\toprule
Model & Settings \\
\midrule
CLiC-Net & Stems with 5/15/31-s kernels, $d = 32$, 10-s tokens pooled to 20-s steps; gated short convolution (width 3); CfC with 64 units and a 64-unit backbone; state updated if $\ge 20\%$ of a step is valid; time scales in $[0.25, 4]$, input gains in $[0, 2]$; forecasting weight $\lambda = 0.5$; three seeds per fold; 96\,200 parameters \\
Cross-attention fusion & Same stems and tokens; sinusoidal time encoding; bidirectional four-head FHR--UC cross-attention with a Gaussian lag bias (centre 30~s, width 60~s at initialisation, learned per head); attention pooling; one token per clinical variable, late fusion; one model per fold; 69\,770 parameters \\
NG229 category & No training; definitions in Table~\ref{tab:nice} \\
\bottomrule
\end{tabular}
\end{table}

\begin{figure}[!htbp]
\centering
\includegraphics[width=0.8\textwidth]{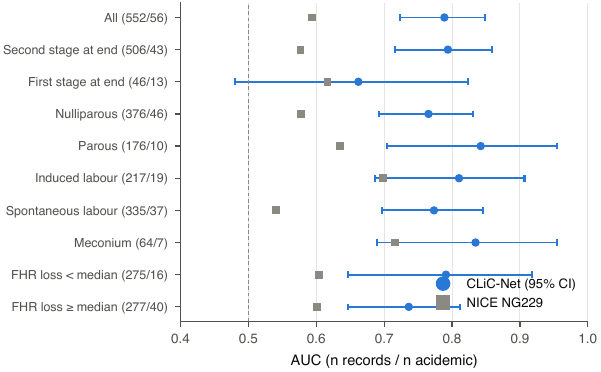}
\caption{AUC of CLiC-Net by subgroup (95\% CI) compared with the NG229 category.}
\label{fig:subgroups}
\end{figure}

\begin{figure}[!htbp]
\centering
\includegraphics[width=0.7\textwidth]{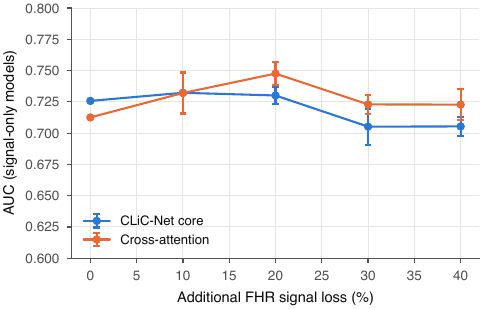}
\caption{AUC of the signal-only CLiC-Net core and the signal-only cross-attention model under additional FHR loss in random 30--120-s bursts (mean of three draws per level).}
\label{fig:robustness}
\end{figure}

\end{document}